\documentclass[journal]{IEEEtran}
\usepackage{amsmath,amssymb,graphicx,array,booktabs,cite}
\graphicspath{{figures/}}
\input{glyphtounicode}
\newcommand{\paperart}{\textwidth}
\newcommand{\wideplot}[2]{\begin{figure*}[!t]\centering
  \includegraphics[width=\paperart]{#1}
  \caption{#2}\label{fig:#1}\end{figure*}}
\usepackage[hidelinks]{hyperref}
\usepackage{orcidlink}
\hypersetup{pdfauthor={Haoyue Yan},pdftitle={A 5-MS/s 100-kHz-BW Noise-Shaping SAR ADC With a Bridged-Load Weighted Comparator in 130-nm CMOS},
  pdfinfo={ORCID={0000-0002-3079-0969},AuthorORCID={https://orcid.org/0000-0002-3079-0969}}}
\begin{document}
\title{A 5-MS/s 100-kHz-BW Noise-Shaping SAR ADC With a Bridged-Load Weighted Comparator in~130-nm~CMOS}
\author{Haoyue Yan\,\orcidlink{0000-0002-3079-0969}, \textit{Member, IEEE}}
\maketitle
\begin{abstract}
A capacitor bridging the weighting nodes of a dynamic comparator presents twice its capacitance to each differential half-circuit and ideally draws no common-mode current. In this 5-MS/s noise-shaping successive approximation register (SAR) analog-to-digital converter (ADC), the bridge matches the added differential load of the original grounded capacitors within 0.04\% using 23.4\% of their plate area, a 76.6\% reduction. Transistor-level simulations in 130-nm CMOS show that, relative to smaller shunts of equal plate area, the bridge reduces comparator energy by 3.44\% and shortens the mean fine-decision delay by 34~ps. Faster common-mode discharge advances regeneration, leaving less time for amplification. In the ninth decision with matched initial voltages, the direct-input gain near regeneration onset falls from 0.327 to 0.213~V/V. With a 25-kHz input and one matched transient-noise record per topology, the bridge saves 1.24\% of total ADC energy at equal plate area. Over a 100-kHz analysis bandwidth, the signal-to-noise-and-distortion ratio (SNDR) falls by 0.832~dB and the Schreier figure of merit by 0.78~dB. Offsetting this SNDR loss would require a 17.43\% reduction in ADC energy.
\end{abstract}
\section{Introduction}
\IEEEPARstart{A}{weighted} comparator converts a sum of input currents into a voltage difference before the latch regenerates. A grounded capacitor on each drain slows both the differential signal and the common-mode discharge. Bridging the drains separates these two effects. The bridge carries differential current but draws no charge as the drains move together. This saves energy on reset and advances the onset of regeneration.

In a noise-shaping SAR ADC with passive feedback, charge sharing attenuates the residue~\cite{guo_12b-enob_2016}, so the comparator must give its residue inputs greater weight. Doubling the passive gain can reduce the required weights to $1{:}1.5{:}6$~\cite{zou2023}. Coarse--fine conversion confines the weighting to the last few decisions~\cite{wang_13-bit_2025}. Here a single filter update serves five fine decisions. The weighting nodes discharge and reset on each one.

Dynamic bias limits the drain swing by raising the tail voltage. At half-supply input common mode, the comparator in~\cite{bindra_dynamic_2018} consumed about 40\% of the energy of its on-chip reference at equal input-referred noise. A floating inverter can hold the output common mode nearly constant~\cite{tang_energy-efficient_2020}. A separate delay can set the latch activation time~\cite{Pahlavanzadeh2021}. With a bridge, only the added load rejects common-mode current. The drains still fall, triggering regeneration.

Two grounded loads separate the effects of capacitor size and connection. The large shunts match the differential load of the bridge. The small shunts match its plate area. Charge balance identifies the paths that draw energy on reset. A latch perturbation reveals how much gain develops before regeneration. We then relate the energy saving to the in-band error the converter can tolerate.

\wideplot{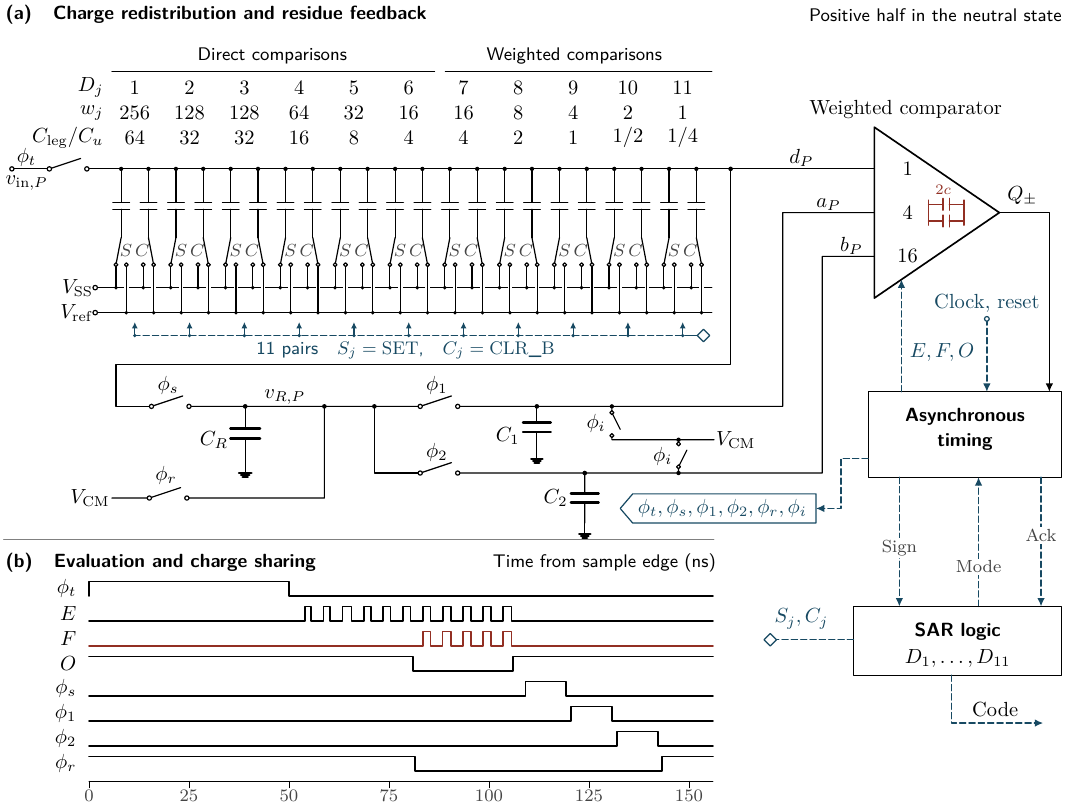}{Coarse--fine converter. (a) Positive half of the split capacitive DAC and passive residue filter. The negative half uses complementary bottom-plate commands. Dashed lines carry control and status signals. The capacitors in red load the weighting nodes. (b) The direct clock $E$ pulses eleven times. The last five pulses coincide with the weighting clock $F$. Phase $\phi_r$ resets $C_R$ after both transfers. Phase $\phi_i$ initializes the memories at startup.}
\section{Residue Feedback and Weighted Decisions}
\subsection{Coarse and Fine Decisions}
The capacitive digital-to-analog converter (CDAC) in Fig.~\ref{fig:array} samples the input during $\phi_t$. Each weight has two equal branches per side for steps of either sign. Switching one branch of capacitance $w_jC_u/4$ per side changes the differential voltage $d$ by
\begin{equation}
 |\Delta d_j|=\frac{2(w_j C_u/4)}{C_D}V_{\rm ref}
             =\frac{w_j}{655}V_{\rm ref}.
 \label{eq:step}
\end{equation}
Here $C_u$ is the unit capacitance and $C_D=327.5C_u$ per side. The repeated weights 128 and 16 provide redundancy. At $V_{\rm ref}=1.2$~V, one unit gives 1.83~mV. The last five decisions span $\pm31$ units. The initial plate pattern combines the previous low-order states for mismatch-error shaping~\cite{Shu2016c} with a prediction of the first digit~\cite{wang_13-bit_2025}. Subtracting this preload from the signed sum gives the output code.

\subsection{Passive Second-Order Residue Filter}
The first six decisions sense only $d$. For $D_7$ through $D_{11}$ the comparator also senses the differential voltages $a$ and $b$ stored on two memory capacitors. The nominal $1{:}4{:}16$ sum is
\begin{equation}
 x=d+4a+16b .\label{eq:sum}
\end{equation}
Two charge transfers set the required weights. During $\phi_s$, the final residue $r[n]$ charges the reset reservoir $C_R$ to $\alpha r[n]$, where $\alpha=C_D/(C_D+C_R)$. Phases $\phi_1$ and $\phi_2$ connect $C_R$ in turn to $C_1$ and $C_2$, each equal to $3C_R$. With complete settling,
\begin{align}
 a[n+1]&=\tfrac34 a[n]+\tfrac{\alpha}{4}r[n],\label{eq:a}\\
 b[n+1]&=\tfrac34 b[n]+\tfrac14 a[n+1].\label{eq:b}
\end{align}
The second transfer starts at the voltage left on the reservoir by the first. With $C_D$ and $C_R$ near 4~pF, the new residue contributes about $r[n]/8$ to $a$ and $r[n]/32$ to $b$. The two contributions are equal after weighting.

For $q=z^{-1}$ and $D=1-3q/4$, the two transfers from $r$ in~\eqref{eq:a} and~\eqref{eq:b} are $\alpha q/(4D)$ and $\alpha q/(16D^2)$. Their weighted sum is $H=\alpha q(D+1)/D^2$. Negative residue feedback gives the linearized noise transfer function
\begin{equation}
 \begin{aligned}
 \mathrm{NTF}&=\frac{1}{1+H}=\frac{D^2}{D^2+\alpha q(D+1)}\\
 &=\frac{(4-3q)^2}{16-8q+3q^2}\quad(\alpha=1/2).
 \end{aligned}
 \label{eq:ntf}
\end{equation}
The dc magnitude is $1/11$ for equal reservoir and DAC capacitances. Equation~\eqref{eq:ntf} assumes fixed weights. In the comparator, the charge delivered by each input pair before regeneration determines its effective weight.

\wideplot{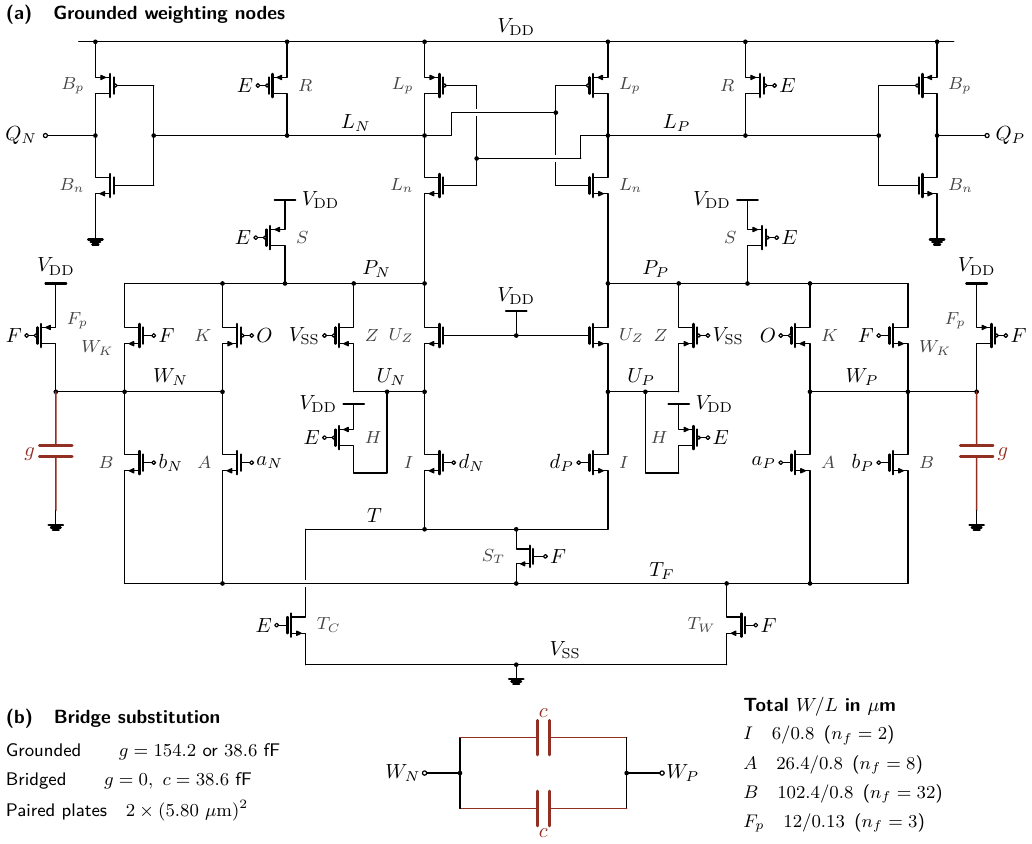}{Weighted comparator. (a) The direct pair $I$ drives the preamplifier on every decision. The two residue pairs $A$ and $B$ contribute through the weighting nodes $W_N$ and $W_P$ during the fine search. Repeated labels denote common controls. Bodies connect to the respective supply rails. (b) Two oppositely oriented capacitors replace the shunts, putting one top plate and one bottom plate on each drain. Device widths are totals.}
\subsection{Switching of the Weighted Input Pairs}
The coarse search isolates the weighting nodes $W$ in Fig.~\ref{fig:comparator}. The direct pair $I$ discharges $U$ through $T_C$. Switches $Z$ and $U_Z$ couple $U$ to the preamplifier nodes $P$. With $O$ high and $F$ low, both links from $W$ to $P$ are off and $F_p$ holds $W$ near the supply.

During fine conversion, $O$ goes low to enable $K$. The rising edge of $F$ releases $W$, enables $W_K$ and $T_W$, and joins the tails through $S_T$. All three pairs discharge $P$. As its common mode falls, the latch regenerates the difference~\cite{razavi_strongarm_2015}. After acknowledgment, $F$ falls and $F_p$ recharges $W$. The memories hold $a$ and $b$ throughout. The unequal source and switch voltages make the current ratios only approximately proportional to the pair widths of 6, 26.4 and 102.4~$\mu$m.

\section{Drain Loading and Regeneration}
\subsection{Matching the Differential Load}
An ideal bridge of total capacitance $C_b$ draws current $i_P=C_b\,d(v_P-v_N)/dt$ at the positive drain. Common-mode motion gives $i_P=0$. With equal and opposite swings $\pm v/2$, the positive drain supplies $C_b\,dv/dt$ while its voltage changes at $(dv/dt)/2$. The differential half-circuit therefore sees $2C_b$.

With $u=u_W=(v_P+v_N)/2$ and $v=v_P-v_N$ at the two weighting nodes, let $g$ be the capacitance to ground at each drain and $c$ the value of each bridge capacitor. The added load stores energy
\begin{align}
 U&=\tfrac12g(v_P^2+v_N^2)+c(v_P-v_N)^2 \nonumber\\
  &=g u^2+\tfrac14(g+4c)v^2 .\label{eq:energy}
\end{align}
Matching two shunts of value $g_{\rm ref}$ requires $C_b=g_{\rm ref}/2$. For uniform capacitance density, the ratio of total bridge to shunt plate area is $C_b/(2g_{\rm ref})=1/4$. In Fig.~\ref{fig:comparator}(b), $C_b=2c$ because the two devices are in parallel. Including the intrinsic loads $C_{c,0}$ and $C_{d,0}$, the half-circuit capacitances are
\begin{equation}
 C_{c,h}=C_{c,0}+g,\qquad C_{d,h}=C_{d,0}+g+4c .
 \label{eq:modes}
\end{equation}
The intrinsic loads vary with bias. The added terminal charges satisfy $Q_P+Q_N=\partial U/\partial u$ and $Q_P-Q_N=2\partial U/\partial v$, giving
\begin{equation}
 Q_P+Q_N=2gu,\qquad Q_P-Q_N=(g+4c)v .
 \label{eq:charge}
\end{equation}
A bridge transfers charge between the drains. Even as the voltages separate, the two terminal currents sum to zero for $g=0$. Substrate parasitics would add a common-mode current.

Shortening each side from 12 to 5.80~$\mu$m reduces the total plate area from 288 to 67.28~$\mu$m$^2$. Perimeter capacitance brings the area ratio to 23.4\%, below the ideal 25\%. The bridge adds $4c=154.226$~fF per side, within 0.04\% of $g_{\rm ref}=154.172$~fF. Grounding those same plates gives one quarter of the added differential load.

\wideplot{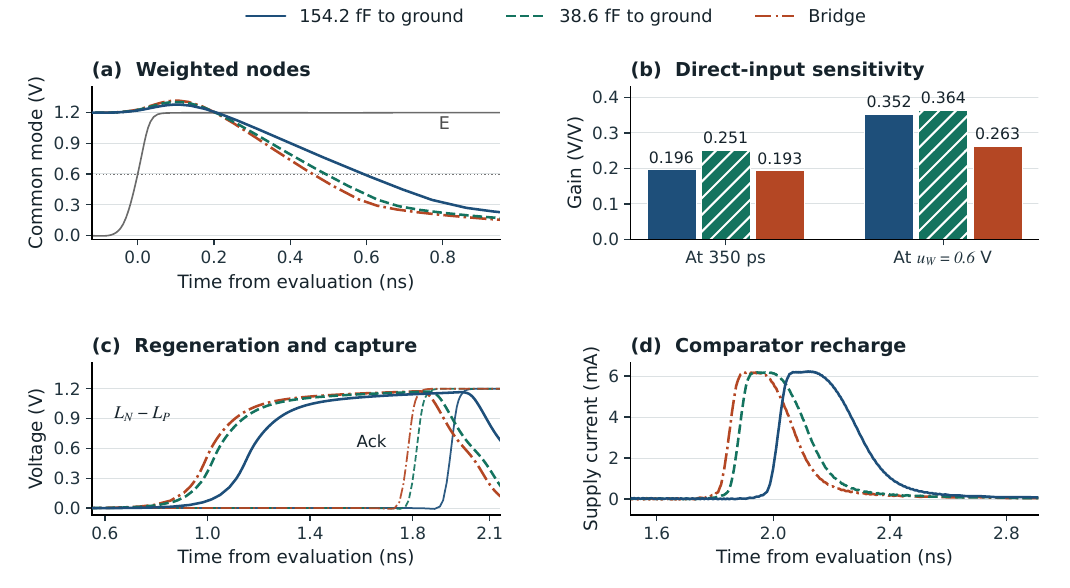}{Discharge and recovery at $D_9$. (a) Common mode $u_W$ of the weighting nodes and clock $E$ (gray). (b) Preamplifier gain from $d$ at a common delay and at each half-supply crossing. (c) Latch differential voltage (heavy) and acknowledgment (light). (d) Comparator supply current. Time is relative to the rising half-supply crossing of $E$.}
\subsection{Signal Development Before Regeneration}
The common-mode swing sets the integration time, whereas the differential capacitance sets the initial signal slope. For a fall $\Delta u$, mean discharge current $I_c$ per side and effective transconductance $g_m$, the time and gain before appreciable latch feedback scale as
\begin{equation}
 T_{\rm int}\simeq\frac{C_{c,h}\Delta u}{I_c},
 \qquad A_{\rm int}\simeq\frac{g_m T_{\rm int}}{C_{d,h}} .
 \label{eq:gain}
\end{equation}
At fixed $C_{d,h}$, a faster common-mode fall leaves less time to develop gain. Small shunts reduce both capacitances in~\eqref{eq:modes}. Their steeper differential ramp can compensate for the shorter integration time.

Integrating white drain-current noise with density proportional to $kT\gamma g_m$ gives voltage variance proportional to $kT\gamma g_m T_{\rm int}/C_{d,h}^2$. Dividing by the squared gain in~\eqref{eq:gain} gives
\begin{equation}
 \sigma_{\rm in,pair}^2\ \propto\ \frac{kT\gamma}{g_m T_{\rm int}} .
 \label{eq:noise}
\end{equation}
Here $k$ is Boltzmann's constant, $T$ the absolute temperature and $\gamma$ the channel noise factor. Although $C_{d,h}$ cancels, $C_{c,h}$ still sets $T_{\rm int}$. Lower gain also increases the input-referred effect of a given latch disturbance.

For equal swings, let $\rho_d=C_{d,h,\mathrm B}/C_{d,h,\mathrm G}$ denote the differential load ratio of bridge (B) to shunts (G). Define
\begin{equation}
 \chi=\frac{(g_m/I_c)_{\mathrm B}}{(g_m/I_c)_{\mathrm G}}
       \frac{C_{c,h,\mathrm B}}{C_{c,h,\mathrm G}} .
 \label{eq:chi}
\end{equation}
The gain ratio is $\chi/\rho_d$. For equal channel noise factors the input-pair noise variance ratio is $1/\chi$. Preserving gain without increasing this variance requires
\begin{equation}
 \chi\geq\max(1,\rho_d). \label{eq:bound}
\end{equation}
At matched differential load, the smaller common-mode capacitance thus requires a higher $g_m/I_c$ to maintain gain. This bound excludes reset noise and regenerative feedback.

\wideplot{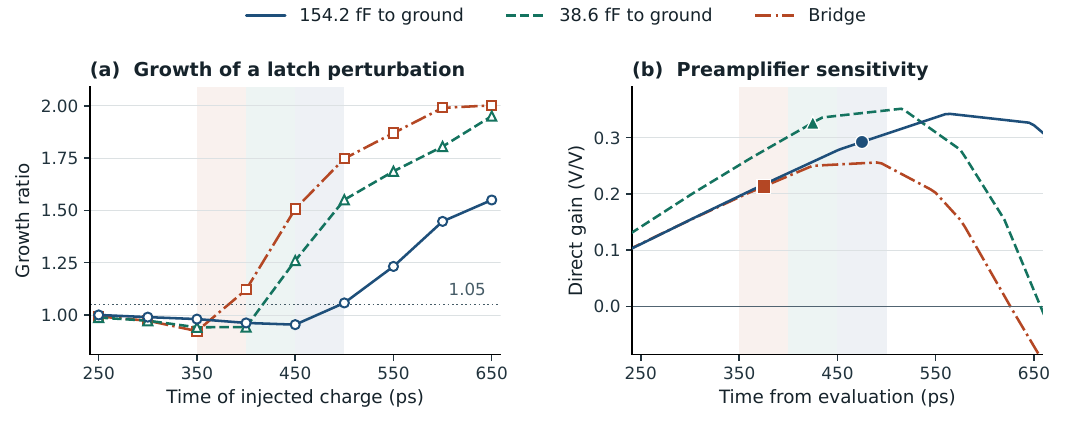}{Regeneration at $D_9$ with $x=1.6$~mV and matched initial voltages. (a) Smaller of the two latch response ratios at 70 and 10~ps after a charge pulse. (b) Direct-input sensitivity at $P$. Shading brackets sustained growth. Filled symbols mark midpoint gains.}
\section{Signal Available to the Latch}
\subsection{Operating Point and Energy per Conversion}
Only the two load capacitors differ among the three circuits. The 130-nm CMOS ADC operates at 25~$^\circ$C with a 1.2-V supply and reference and 5-fF output loads. The input is a 25-kHz sinusoid sampled at 5~MS/s. The differential peak amplitude is 0.888~V and the input common mode is 0.6~V.

The energy per conversion includes reset and recovery. We sum the signed work drawn from the analog, reference, digital, timing and common-mode supplies between rising sample edges. The comparator draws from the analog supply. The supplement gives the work of the ideal stimulus sources separately. With noise disabled, all three loads give identical decisions in eight consecutive conversions after startup.

\subsection{Common-Mode Fall and Decision Delay}
Matching the differential load nearly preserves the early gain. At 350~ps, the direct sensitivity $\partial(P_N-P_P)/\partial d$ differs by less than 2\% between the bridge and large shunts (Fig.~\ref{fig:waveforms}). The bridge reaches $u_W=0.6$~V earlier, with a gain of 0.263~V/V versus 0.352~V/V for the large shunts and 0.364~V/V for the small ones.

With the bridge, $u_W$ falls from 1.1 to 0.6~V in 210~ps on average. At a mean half-tail current of 717~$\mu$A, adding the shunt charge $g\Delta u$ predicts 318 and 237~ps for the large and small shunts, within 1.4~ps of the corresponding means before rounding. The half-tail charge divided by the swing gives an effective 301~fF including current diverted to other nodes. Removing 154.2~fF at fixed differential load would then require $1.51$ times the original $g_m/I_c$ in~\eqref{eq:bound}.

The buffer differential reaches 0.6~V earlier with the bridge, by 162~ps relative to large shunts and 32~ps relative to small shunts. Qualification adds 843--844~ps in all three cases.

\subsection{Gain at Regeneration Onset}
Regeneration begins when a small differential disturbance in the latch starts to grow. To compare loads, we match six gate voltages and ten internal voltages, then release the nodes so that kickback reaches the input capacitors. Across eleven unperturbed states, the initial tail voltages agree within 9.2~$\mu$V.

Charge pulses of both signs and two magnitudes bracket this onset (Fig.~\ref{fig:growth}). For each magnitude the response at 70~ps must exceed that at 10~ps by 5\% at two successive injection times. At $D_9$, the onset intervals are 350--400~ps with the bridge, 400--450~ps with the small shunts and 450--500~ps with the large shunts. The respective midpoint gains are 0.213, 0.327 and 0.292~V/V. The bridge also gives the lowest gain at $D_7$ and $D_{11}$. At $D_7$ the bridge and small shunts share an onset interval but give gains of 0.232 and 0.303~V/V, respectively.

The mean direct-pair transconductance during the 0.5-V fall at $D_9$ differs by less than 1\% across loads. Its time integral falls from 124.4~fF with large shunts to 82.1~fF with the bridge. If this interval dominated the pair noise in~\eqref{eq:noise}, the rms noise would rise by a factor of 1.23.

Loading also changes the residue weights. In one $D_7$ state, the sensitivity to $b$ relative to $d$ is 14.31 with the small shunts, 10.6\% below the nominal 16.

\wideplot{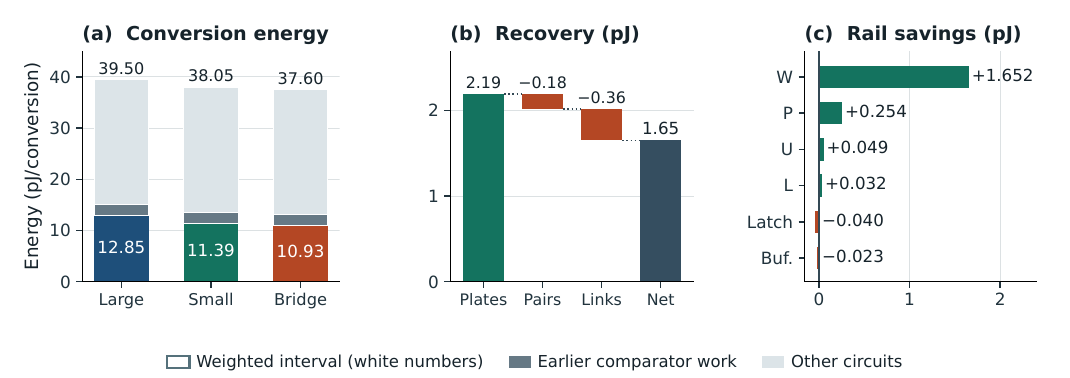}{Energy with transient noise disabled. (a) Colored segments span the five weighted decisions and recovery. (b) Recovery at the weighted reset pair, large shunts minus bridge. The link term includes the reset-gate correction. (c) Full-cycle savings by comparator path. $W$, $P$, $U$ and $L$ identify reset paths.}
\section{Recharge Energy and Decision Noise}
\subsection{Reset Current Paths}
Recharging the large shunts after a full discharge costs $2gV_{\rm DD}^2$ per decision, or 2.22~pJ for five decisions. This bound assumes monotone swings within the rails. The plates account for 2.19~pJ of recovery work (Fig.~\ref{fig:energy}). The bridge eliminates this contribution but diverts current through the residue pairs and the links to $P$. These paths offset 0.18 and 0.36~pJ, respectively, leaving a saving of 1.65~pJ at the weighted reset pair. The current balance gives supply work but cannot separate device losses.

Resetting $P$, $U$ and $L$ saves another 0.34~pJ. Regeneration and buffering cost 0.06~pJ more. Converter energy falls from 39.50 to 37.60~pJ, a 4.82\% reduction. Shrinking the shunts alone gives 38.05~pJ and accounts for 76\% of the saving. Reconnecting the smaller plates as a bridge saves the remaining 0.46~pJ, or 1.20\% at equal area.

At fixed sample rate and bandwidth, the maximum signal-to-noise-and-distortion ratio (SNDR) loss compatible with an unchanged Schreier figure of merit is
\begin{equation}
 \Delta_{\rm lim}=10\log_{10}(E_{\rm sh}/E_{\rm br}) .
 \label{eq:parity}
\end{equation}
Here $E_{\rm sh}$ and $E_{\rm br}$ are whole-converter energies with shunts and a bridge. With noise disabled, the savings offset 0.215 and 0.052~dB relative to the large and small shunts, respectively.

\subsection{Decision Width at Fixed History}
At $D_9$, feedback reverses the input sensitivity at $P$ before the latch differential reaches 60~mV. The probability of either final sign gives a separate measure of transition width.

For a direct-input increment $\delta$ at fixed history, we fit the probability of a positive decision to
\begin{equation}
 \Pr(Q=+1\mid\delta)=\Phi[(\delta-\delta_0)/\sigma_{\rm tr}]
 \label{eq:width}
\end{equation}
where $\Phi$ is the standard normal cumulative distribution, $\delta_0$ the midpoint and $\sigma_{\rm tr}$ the input-referred width. The 16\%--84\% transition spans about $2\sigma_{\rm tr}$. Resampling the same 24 noise seeds as blocks preserves the pairing across levels and loads.

The widths in Table~\ref{tab:circuit} give bridge-to-shunt ratios of 1.47 [1.02, 2.26] for the large shunts and 1.10 [0.90, 1.35] for the small ones. Only the first paired 95\% interval excludes unity. Imposing the clocks and inputs externally broadens the bridge transition but shifts the two initial tail voltages from 431 and 442~mV to 650 and 686~mV. The change in width cannot be ascribed to timing alone.
\begin{table}[!t]
\caption{Controlled Comparison of the Three Comparator Loads}\label{tab:circuit}
\centering\footnotesize
\setlength{\tabcolsep}{2.65pt}
\renewcommand{\arraystretch}{1.075}
\begin{tabular*}{\columnwidth}{@{\extracolsep{\fill}}lrrr@{}}\toprule
Quantity & Large shunts & Small shunts & Bridge \\
\midrule
\multicolumn{4}{@{}l}{\textit{Load capacitors}}\\
Plate area ($\mu$m$^2$) & 288.0 & 67.3 & 67.3 \\
Added $C_{c,h}$ (fF) & 154.2 & 38.6 & 0.0 \\
Added $C_{d,h}$ (fF) & 154.2 & 38.6 & 154.2 \\
\midrule
\multicolumn{4}{@{}l}{\textit{Transient noise disabled}}\\
Fall time (ps) & 316 & 237 & 210 \\
Fine delay (ns) & 1.930 & 1.799 & 1.767 \\
Comparator (pJ) & 15.00 & 13.53 & 13.07 \\
Converter (pJ) & 39.50 & 38.05 & 37.60 \\
\midrule
\multicolumn{4}{@{}l}{\textit{Fixed input history, 24 noise seeds}}\\
$D_9$ width (mV) & 1.04 & 1.40 & 1.54 \\
95\% limits (mV) & [0.68, 1.37] & [1.01, 1.71] & [1.17, 1.83] \\
\midrule
\multicolumn{4}{@{}l}{\textit{25-kHz input with transient noise}}\\
Fine delay (ns) & 1.947 & 1.810 & 1.776 \\
Comparator (pJ) & 15.04 & 13.56 & 13.10 \\
Converter (pJ) & 38.68 & 37.21 & 36.75 \\
SNDR (dB) & 84.69 & 84.18 & 83.34 \\
Schreier FoM (dB) & 171.83 & 171.48 & 170.70 \\
\bottomrule\end{tabular*}
\par\smallskip\begin{minipage}{\columnwidth}\footnotesize Plate areas sum both capacitors. Delay from evaluation to acknowledgment averages 40 fine decisions without noise and 25\,000 per noisy record. The $D_9$ widths refer to one asynchronous state. Energies are per conversion.\end{minipage}
\end{table}
\subsection{Voltage Scatter Referred to the Input}
At the nominal half-supply crossing of $u_W$, the bridge reduces the rms scatter of $P_N-P_P$ from 0.429 to 0.351~mV relative to the small shunts. The slope of the mean response falls more sharply, from 0.362 to 0.262~V/V. Dividing by the slope reverses the ordering. The input-referred scatter rises from 1.18 to 1.34~mV, a paired ratio of 1.13 [1.02, 1.30].

The scatter is sampled before capture. The difference in final decision width at equal plate area remains unresolved.
\renewcommand{\paperart}{0.935\textwidth}
\wideplot{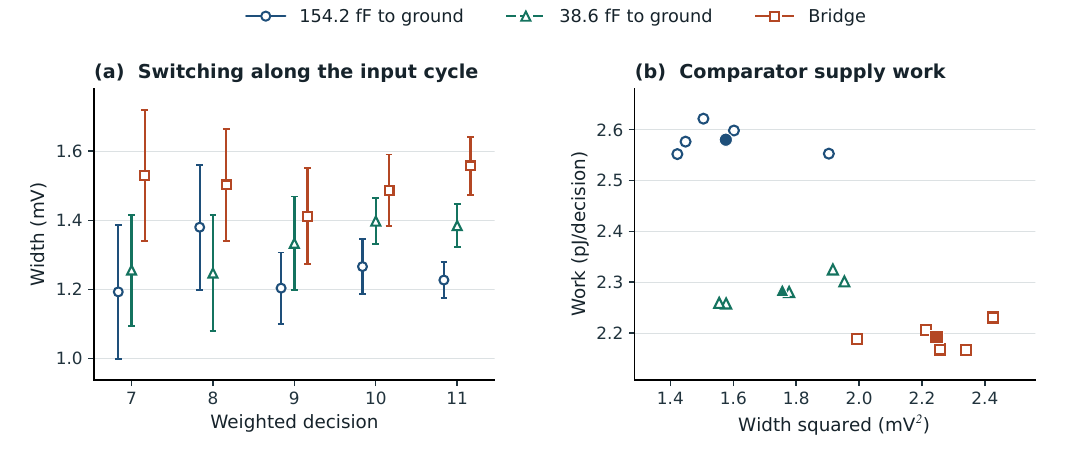}{Fine decisions over the input cycle. (a) Each width uses 5000 signs. Bars give approximate 95\% intervals from 25 input periods. (b) Comparator supply work versus squared transition width. Open symbols denote steps and filled symbols the means of both coordinates. The last step includes recovery.}
\subsection{Five Weighted Decisions Along the Input Cycle}
In the full converter, each transition width also reflects history, kickback~\cite{figueiredo_kickback_2006} and departures from the weights in~\eqref{eq:sum}. At each step we fit~\eqref{eq:width} to 5000 signs using $x$ sampled 50~ps before the rising edge of $E$.

The bridge gives wider transitions at all five steps (Fig.~\ref{fig:trajectory}). The excess over the small shunts ranges from 0.08~mV at $D_9$ to 0.27~mV at $D_7$. Fitting the weights separately or omitting any one input period preserves the ordering. Intervals allowing for short-range correlation between periods~\cite{newey1987} overlap appreciably at $D_9$.

The five decisions and recovery draw 10.96~pJ with the bridge and 11.42~pJ with small shunts. The bridge saves energy at every step and shortens the mean delay from $E$ to acknowledgment by 34~ps. Peak differential DAC disturbances at $D_7$ average 228 and 227~$\mu$V, respectively. Latch and buffer signs agree at all 75\,000 fine acknowledgments.
\section{Converter Accuracy and Load Selection}
\subsection{In-Band Error and Energy}
Each spectrum in Fig.~\ref{fig:spectrum} spans 5000 samples, or 25 periods of the 25-kHz input. The 100-kHz analysis band includes the fourth harmonic. All three records use one common seed for transient noise from 1~kHz to 4~GHz.

At equal plate area, the bridge raises the in-band spurious-free dynamic range (SFDR) from 96.29 to 96.68~dB. The total residual power nevertheless rises from 3.82 to 4.63 parts per billion of the tone power. The three harmonic bins account for only 0.091 parts per billion with the bridge. Most of the excess lies outside these bins.
\wideplot{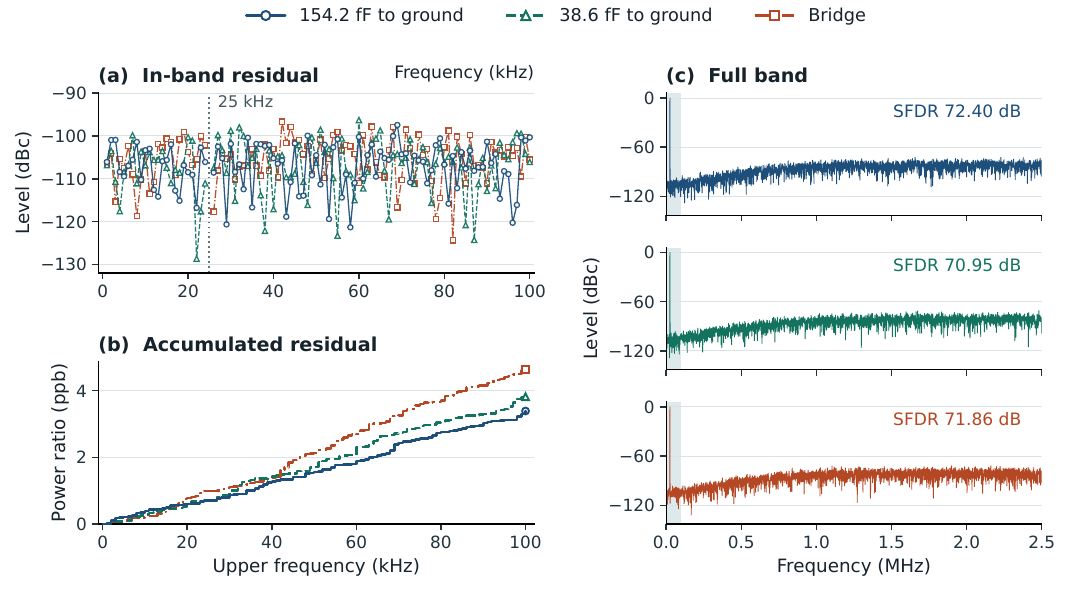}{Output spectra at 5~MS/s for a 25-kHz input. (a) Residual relative to the omitted tone. Bin spacing is 1~kHz. (b) Accumulated residual power relative to the tone. (c) Spectra through Nyquist in legend order. Shading identifies the 100-kHz analysis band.}

With the small shunts, the comparator draws 36.5\% of the ADC energy. The bridge saves 0.466~pJ (3.44\%) in the comparator. Other circuits draw 4~fJ more in total, leaving a net saving of 0.462~pJ (1.24\%). For analysis bandwidth $B$, sampling rate $f_s$ and energy per conversion $E$, the Schreier figure of merit is
\begin{equation}
 \mathrm{FoM}_{\rm S}=\mathrm{SNDR}+10\log_{10}\!\left(\frac{B}{f_s E}\right),
 \label{eq:fom}
\end{equation}
with $B$ in hertz and $f_sE$ in watts. Let $\Delta_{\rm S}$ be the SNDR loss in decibels and $\eta=1-E_{\rm br}/E_{\rm sh}$ the fractional energy saving. From~\eqref{eq:parity} and~\eqref{eq:fom}, the bridge preserves or improves the figure of merit only if
\begin{equation}
 \eta\ \geq\ \eta_{\min}=1-10^{-\Delta_{\rm S}/10} .\label{eq:criterion}
\end{equation}
\begin{table*}[!t]
\caption{Noise-Shaping SAR ADCs With Different Residue Paths}\label{tab:published}
\centering\footnotesize
\setlength{\tabcolsep}{2.7pt}
\renewcommand{\arraystretch}{0.94}
\begin{tabular*}{\textwidth}{@{\extracolsep{\fill}}lccccccc@{}}\toprule
Publication & ESSCIRC~2016 & JSSC~2020 & ISSCC~2021 & JSSC~2022 & JSSC~2022 & TCAS-II~2025 & \textbf{This work} \\
Reference & \cite{guo_12b-enob_2016} & \cite{jie_cascaded_2020} & \cite{liu_271_2021} & \cite{li_73-w_2022} & \cite{zhang_13-bit_2022} & \cite{wang_13-bit_2025} & --- \\
\midrule
Architecture & Passive & Cascaded & Capacitor & Duty-cycled & Hybrid & Passive & Bridged \\
 & integrator & EF & stacking & amplifier & EF--CIFF & coarse--fine & coarse--fine \\
Shaping order & 1 & 4 & 4 & 2 & 3 & 2 & 2 \\
CMOS (nm) & 130 & 28 & 40 & 65 & 130 & 130 & 130 \\
Supply (V) & 1.2 & 1 & 1.1 & 1.2 & 1.2 & 1.2 & 1.2 \\
$f_s$ (MS/s) & 2 & 2 & 5 & 1 & 2 & 5 & 5 \\
Bandwidth (kHz) & 125 & 100 & 250 & 31.25 & 125 & 100 & 100 \\
OSR & 8 & 10 & 10 & 16 & 8 & 25 & 25 \\
\midrule
SNDR (dB) & 74 & 87.6 & 93.3 & 80 & 79.57 & 81.54 & 83.34 \\
ENOB (bits) & 12.00 & 14.26 & 15.21 & 13.00 & 12.93 & 13.25 & 13.55 \\
SFDR (dB) & 95 & 102.8 & 104.4 & 98 & 94.75 & 97.7 & 96.68\textsuperscript{a} \\
Power ($\mu$W) & 61 & 120 & 340 & 7.3 & 96 & 305 & 183.74 \\
Energy (pJ) & 30.5 & 60 & 68 & 7.3 & 48 & 61 & 36.75 \\
Schreier FoM (dB) & 167 & 176.8 & 182 & 176.3 & 170.7 & 166.7 & 170.70 \\
Active area (mm$^2$) & 0.13 & 0.02 & 0.094 & 0.043 & 0.165 & 0.216 & N/A \\
\bottomrule
\end{tabular*}
\par\smallskip\begin{minipage}{\textwidth}\footnotesize
The six cited converters were measured in silicon. This work reports a nominal transistor-level simulation with a 25-kHz tone. ENOB is $(\mathrm{SNDR}-1.76)/6.02$, the oversampling ratio (OSR) is $f_s/(2B)$ and energy is $P/f_s$. Schreier figures retain the published rounding. N/A denotes unavailable area.
\par\textsuperscript{a}\,In-band SFDR (100~kHz). The bridge gives 71.86~dB through Nyquist. Published SFDR bandwidths may differ.
\end{minipage}
\end{table*}
Both energies include all five supplies over a full cycle.

At equal area, the drop from 37.21 to 36.75~pJ offsets 0.054~dB of the 0.832-dB SNDR loss. Breaking even requires a 17.43\% saving by~\eqref{eq:criterion}, or at most 30.73~pJ per conversion. With other energy fixed, comparator energy would have to fall by 47.8\%. The figure of merit falls from 171.48 to 170.70~dB, a loss of 0.78~dB.

Against the large shunts, a 4.99\% saving offsets 0.222~dB of a 1.350-dB loss, leaving a 1.13-dB deficit. Differences use unrounded values. Including stimulus work preserves the ordering. Variation across seeds remains unknown.
\subsection{Common-Mode Swing and Terminal Voltages}
The quiet charge model predicts the mean fall times over 25\,000 fine decisions per load within 2.1~ps. Including the higher initial tail voltage at $D_7$ gives mean peak voltages within 0.9~mV (supplement, Table~SXV).

In the quiet converter, the bridge raises peak $|V_{\rm GS}|$ at $K$ from 1.285 to 1.327~V. Switch $Z$ reaches 1.329~V. The buffer gate-to-drain peak remains 1.347~V. Assessing reliability requires device limits for both the amplitude and duration of these excursions.

\subsection{When to Bridge the Weighting Nodes}
At fixed differential load, reducing common-mode capacitance trades gain at regeneration for lower reset energy. This drain transient differs from the input threshold shift caused by charge retained at residue handoff in an incremental ADC~\cite{yan_iadc_2026}.

At equal plate area, the saving permits the rms in-band error relative to the tone to rise by 0.63\% at constant Schreier FoM. It rises by 10.05\% (supplement, Section~VI).

Full recovery of the lost accuracy permits at most 92~fJ of extra work per fine decision, enough to charge 64~fF through 1.2~V. Bias changes must preserve both residue weights.

Longer integration leaves less time for reset. Two large-shunt decisions missed the 150-mV reset criterion but cleared before the next command. The incomplete test leaves energy at equal decision noise unresolved.
\par Table~\ref{tab:published} compares residue paths. At 100~kHz, cascaded error feedback (EF)~\cite{jie_cascaded_2020} and passive coarse--fine conversion~\cite{wang_13-bit_2025} differ in oversampling and calibration. The hybrid filter in~\cite{zhang_13-bit_2022} combines EF and cascaded integrator feedforward (CIFF). Only Table~\ref{tab:circuit} isolates the comparator load.
\section{Conclusion}
The bridge matches the added differential load with 23.4\% of the original shunt plate area, a 76.6\% reduction. At equal plate area, it saves 3.44\% of comparator energy and shortens the mean fine-decision delay by 34~ps. Regeneration begins at a lower preamplifier gain. In one matched 25-kHz transient-noise record per topology, ADC energy falls by 1.24\%, SNDR by 0.832~dB and the Schreier figure of merit by 0.78~dB. Breaking even would require a 17.43\% energy saving. The bridge is useful when the differential load is fixed and the gain meets the noise budget. If a lighter load suffices, small shunts give higher SNDR.

\bibliographystyle{IEEEtran}
\bibliography{references}
\end{document}